\documentclass[twocolumn,aps,amsmath,amssymb,floatfix,superscriptaddress,prl,longbibliography]{revtex4-2}
\usepackage{graphicx}
\usepackage{dcolumn}
\usepackage{bm}
\usepackage{xspace}
\usepackage[colorlinks]{hyperref}
\usepackage{color}
\usepackage{xcolor}
\usepackage{tabularx}
\usepackage[flushleft]{threeparttable}
\usepackage{multirow}
\usepackage[normalem]{ulem}

\begin{document}
	\title{Spin Excitons Modulated by Magnetic Orders in a Magnetic Weyl Semimetal NdAlSi}
	\author{Bo~Zhang}
\altaffiliation{These authors contributed equally to this work.}
	\affiliation{National Laboratory of Solid State Microstructures and Department of Physics, Nanjing University, Nanjing 210093, China}
	\affiliation{Department of Mathematics and Physics, Suzhou Polytechnic University, Suzhou 215000, China}
\author{Junbo~Liao}
\altaffiliation{These authors contributed equally to this work.}
	\author{Lihao~Xia}
\altaffiliation{These authors contributed equally to this work.}
\affiliation{National Laboratory of Solid State Microstructures and Department of Physics, Nanjing University, Nanjing 210093, China}
	\author{Zhentao~Huang}
\affiliation{National Laboratory of Solid State Microstructures and Department of Physics, Nanjing University, Nanjing 210093, China}
\affiliation{Institute of High Energy Physics, Chinese Academy of Sciences (CAS), Beijing 100049, China}
\affiliation{Spallation Neutron Source Science Center, Dongguan 523803, China}
	\author{Yanyan~Shangguan}
	\author{Shufan~Cheng}
	\author{Hao~Xu}
	\author{Zihang~Song}
	\author{Shuai~Dong}
	\author{Maofeng~Wu}
	\affiliation{National Laboratory of Solid State Microstructures and Department of Physics, Nanjing University, Nanjing 210093, China}
	\author{Wei~Wang}
	\affiliation{School of Science, Nanjing University of Posts and Telecommunications (NUPT), Nanjing 210023, China}
	\author{Ryoichi Kajimoto}
	\author{Mitsutaka Nakamura}
	\affiliation{J-PARC Center, Japan Atomic Energy Agency (JAEA), Tokai, Ibaraki 319-1195, Japan}
	\author{Song~Bao}
	\email{songbao@nju.edu.cn}
	\affiliation{National Laboratory of Solid State Microstructures and Department of Physics, Nanjing University, Nanjing 210093, China}
\affiliation{Collaborative Innovation Center of Advanced Microstructures and Jiangsu Physical Science Research Center, Nanjing University, Nanjing 210093, China}
	\author{Zhao-Yang~Dong}
\email{zhydong@njust.edu.cn}
\affiliation{Department of Applied Physics, Nanjing University of Science and Technology, Nanjing 210094, China}
	\author{Shun-Li~Yu}
	\email{slyu@nju.edu.cn}
	\affiliation{National Laboratory of Solid State Microstructures and Department of Physics, Nanjing University, Nanjing 210093, China}
    \affiliation{Collaborative Innovation Center of Advanced Microstructures and Jiangsu Physical Science Research Center, Nanjing University, Nanjing 210093, China}
	\author{Jian-Xin~Li}
	\email{jxli@nju.edu.cn}
	\affiliation{National Laboratory of Solid State Microstructures and Department of Physics, Nanjing University, Nanjing 210093, China}
    \affiliation{Collaborative Innovation Center of Advanced Microstructures and Jiangsu Physical Science Research Center, Nanjing University, Nanjing 210093, China}
    \affiliation{Jiangsu Key Laboratory of Quantum Information Science and Technology, Nanjing University, Suzhou, 215163, China}
	\author{Jinsheng~Wen}
	\email{jwen@nju.edu.cn}
	\affiliation{National Laboratory of Solid State Microstructures and Department of Physics, Nanjing University, Nanjing 210093, China}
    \affiliation{Collaborative Innovation Center of Advanced Microstructures and Jiangsu Physical Science Research Center, Nanjing University, Nanjing 210093, China}
    \affiliation{Jiangsu Key Laboratory of Quantum Information Science and Technology, Nanjing University, Suzhou, 215163, China}
	\date{\today}

\begin{abstract}

We report the observation of dispersive spin excitons in the rare-earth magnetic Weyl semimetal NdAlSi through comprehensive thermodynamic and inelastic neutron scattering measurements. Notably, the behavior of spin excitons is strongly modulated by magnetic order: they remain dispersive in the paramagnetic phase, shift to higher energies and broaden in the incommensurate antiferromagnetic phase, and split into distinct branches in the commensurate ferrimagnetic phase. To elucidate the microscopic origin of this evolution, we construct an effective crystal electric field (CEF)--exchange model and calculate the excitation spectra within the random-phase approximation. This framework consistently accounts for the observed excitation dispersions and mode splitting by incorporating two magnetic-order-dependent effects: an effective renormalization of the local CEF environment associated with the concomitant reconstruction of the itinerant electronic structure across the magnetic phases, and exchange-generated molecular fields that lift the Kramers degeneracy. Our findings reveal the interplay among localized $4f$ states, itinerant electrons, and magnetic order, and establish NdAlSi as a model platform for studying collective CEF excitations in rare-earth quantum materials.

\end{abstract}

\maketitle

Rare-earth compounds with partially filled $4f$ orbitals exhibit a rich variety of emergent quantum phenomena, such as heavy fermion behavior~\cite{RN313,PhysRevB.31.4966}, unconventional superconductivity~\cite{RevModPhys.81.1551,PhysRevB.97.075149}, and quantum spin liquid states~\cite{science.aay0668,RN314,RN321}. These phenomena arise from the competition among multiple energy scales of comparable magnitude, including electronic correlations, spin-spin exchange interactions, spin-orbit coupling (SOC), and CEF effects. For instance, in layered heavy-fermion superconductors like Ce$M$In$_5$ ($M$ = Co, Rh, Ir), the competition between Ruderman-Kittel-Kasuya-Yosida (RKKY) exchange interactions and Kondo screening governs the evolution between antiferromagnetism and superconductivity~\cite{PhysRevB.96.045107,RN311,PhysRevB.81.195107}. In layered tritellurides $R\mathrm{Te}_3$ ($Re$ = rare earth), the coupling between localized $4f$ moments and conduction electrons can be tuned, which gives rise to unconventional charge density wave (CDW) transitions~\cite{KDeguchi_2009,NATALI20131316,RN312,PhysRevB.52.14516,PhysRevB.71.085114,advs.202004762}. Strong SOC-induced anisotropy in the triangular-lattice rare-earth chalcogenides $ARCh_2$ ($A$ = alkali; $Ch$ = O, S, Se) produces magnetic frustration that suppresses long-range magnetic order down to millikelvin temperatures, making these materials promising candidates for quantum spin liquid states~\cite{Liu_2018}. This diversity of phenomena highlights rare-earth compounds as a fertile platform for realizing highly entangled ground states and exotic collective excitations, and for exploring strongly correlated quantum matter.

\begin{figure*}[t]
	\centerline{\includegraphics[width=0.95\textwidth]{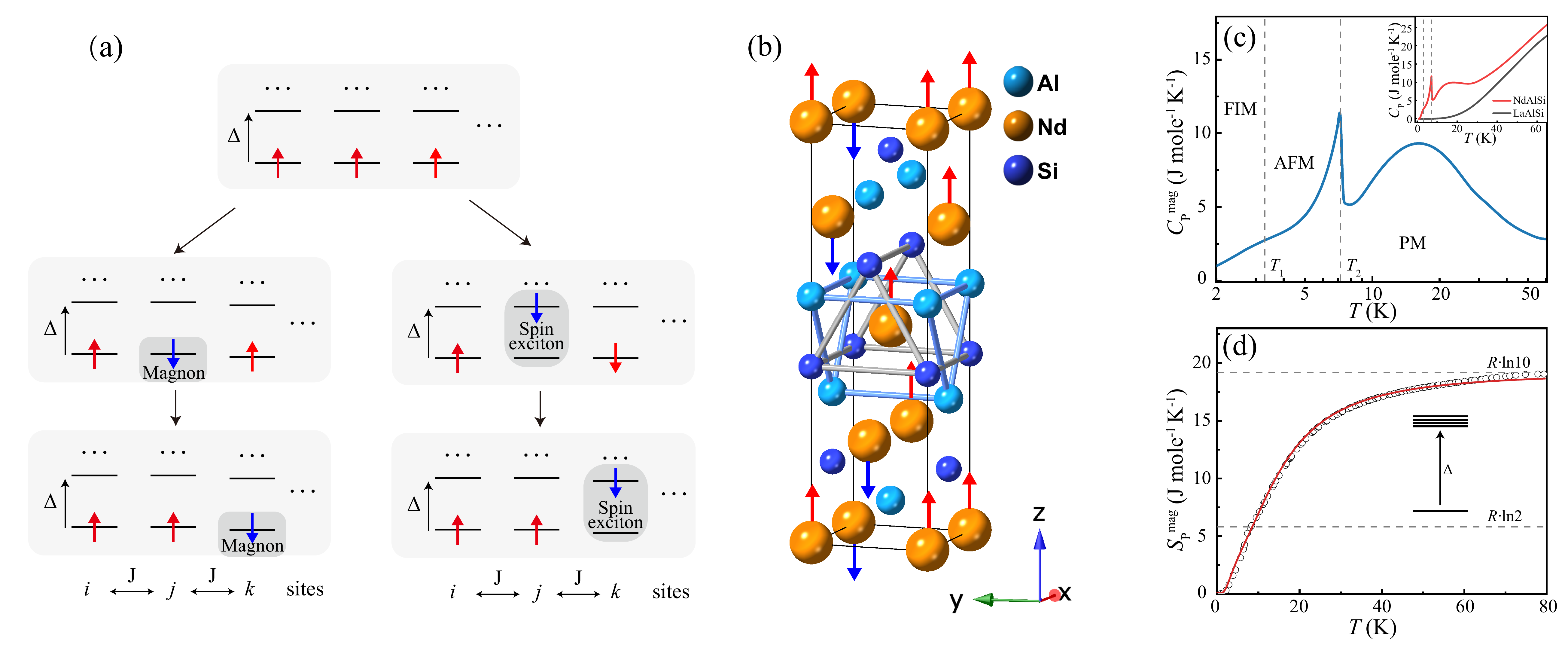}}
		\caption{\label{fig1}{
				 {(a) Schematics for the creation and propagation of magnons and spin excitons in a ferromagnetic system. Horizontal lines denote CEF levels with gap $\Delta$. Left panel: A neutron-induced spin flip within the CEF ground state creates a magnon (middle) that propagates via intersite exchange (bottom). Right panel: A neutron excites a local spin to a higher CEF level (middle), creating a spin exciton which acquires dispersion through exchange interaction $J$. (b) The crystal structure of NdAlSi, which forms in a tetragonal lattice with noncentrosymmetric space group $I4_{1}md$ (No.~109). Solid bonds highlight the local coordination environment surrounding the $\text{Nd}^{3+}$ ions. The arrows indicate the up-down-down ($\uparrow\downarrow\downarrow$) spin configuration in the commensurate FIM phase. (c) Magnetic specific heat of NdAlSi. The inset shows the raw specific heat data along with the phonon contribution estimated from the nonmagnetic analogue LaAlSi. Gray dashed lines label two magnetic transition temperatures, $T_{1}$ and $T_{2}$, separating the commensurate FIM, incommensurate AFM, and PM phases. (d) Magnetic entropy of NdAlSi. The red solid curve is calculated using a two-level Schottky model with an effective CEF excitation gap of $\varDelta \sim$ 4~meV.}}}
\end{figure*}

Among the competing energy scales in rare-earth materials, the CEF plays a crucial role in lifting the degeneracy of the $f$-electron multiplets, thereby shaping the low-energy electronic and magnetic properties of rare-earth ions. Due to the strongly localized nature of $f$ orbitals, CEF excitations are traditionally regarded as localized and dispersionless, with each ion responding independently to its local electrostatic environment. This localized picture can break down when exchange interactions become comparable to the relevant CEF energy scales in a strong SOC system, allowing CEF excitations to acquire dispersion through intersite interactions. These dispersive excitations, known as spin excitons~\cite{gao2023diffusive,PhysRevB.102.134404,zimmermann2023coherent,PhysRevB.109.075159,PhysRevResearch.6.043011,PhysRevLett.27.1530,PhysRevLett.34.587,PhysRevB.56.11666}, can provide a direct manifestation of the coupling between localized orbital states and spin correlations. Fig.~\ref{fig1}(a) illustrates the distinction between magnons and spin excitons, using a ferromagnetic system as an example. Unlike magnons, which are collective spin-flip excitations typically involving states within the ground CEF manifold~\cite{10.1093/oso/9780198520276.001.0001,PhysRevLett.130.206702,PhysRevB.88.214419,10.1093/nsr/nwaf354,PhysRevB.106.155136,PhysRevResearch.6.043011}, spin excitons arise from local transitions between different CEF levels and acquire dispersion through intersite exchange interactions. They can therefore propagate in both paramagnetic and magnetically ordered phases~\cite{gao2023diffusive,PhysRevB.102.134404,zimmermann2023coherent,PhysRevB.109.075159,PhysRevResearch.6.043011,PhysRevLett.27.1530,PhysRevLett.34.587,PhysRevB.56.11666}. Although magnetic order is not required for their formation, their energies, dispersions, and linewidths can change markedly across magnetic transitions. However, previous studies have focused mainly on insulating magnets~\cite{gao2023diffusive,zimmermann2023coherent,PhysRevB.109.075159,PhysRevResearch.6.043011,PhysRevLett.27.1530,PhysRevLett.34.587,PhysRevB.56.11666}, leaving the evolution of spin excitons across different magnetic phases in itinerant systems---where local CEF excitations are coupled to itinerant electrons and magnetic order---largely unexplored.

In this context, the 4$f$ rare-earth system NdAlSi has attracted considerable attention recently as a magnetic Weyl semimetal that simultaneously breaks time-reversal and inversion symmetries [Fig.~\ref{fig1}(b)] (Refs.~\onlinecite{gaudet2021weyl,wang2022ndalsi,PhysRevB.108.205143,PhysRevB.111.045163,10.1002/adma.202419559}). This symmetry-breaking gives rise to multiple magnetic phase transitions, reflecting the complex interplay between magnetic interactions and electronic structure. Previous neutron diffraction measurements have established that the ground state is a canted commensurate up-down-down ($\uparrow\downarrow\downarrow$) ferrimagnetic (FIM) phase \cite{gaudet2021weyl,wang2022ndalsi}. The magnetization exhibits pronounced anisotropy, with the ratio of out-of-plane to in-plane magnetic susceptibility ($\chi_{c} / \chi_{ab}$) exceeding $80$ at $2\,\mathrm{K}$~\cite{gaudet2021weyl}. Upon warming, the system undergoes a transition into an incommensurate helical antiferromagnetic (AFM) phase, whose modulation wave vector coincides with the nesting vector connecting two topologically nontrivial Fermi pockets~\cite{gaudet2021weyl,wang2022ndalsi,PhysRevB.109.L201108,PhysRevX.14.021012,PhysRevB.108.205143,PhysRevB.108.L161106}, indicating the close connection between magnetic order and itinerant electrons \cite{gaudet2021weyl,RN322}. These transitions are captured in the specific heat, which exhibits anomalies at $T_1 = 3.3$~K and $T_2 = 7.2$~K~[Fig.~\ref{fig1}(c)], consistent with magnetization and resistivity measurements (Fig.~S1 in Supplemental Material (SM)~\cite{SM}). A broad Schottky peak centered near 18~K signifies a CEF gap of the Nd$^{3+}$ multiplet, whose proximity to the magnetic ordering temperatures indicates that exchange and CEF energy scales are comparable. Together, these properties make NdAlSi an ideal candidate for exploring complex magnetic behaviors driven by intricate coupling between electronic and magnetic degrees of freedom~\cite{PhysRevB.109.L201108}.

\begin{figure*}[t]
	\centerline{\includegraphics[width=\textwidth]{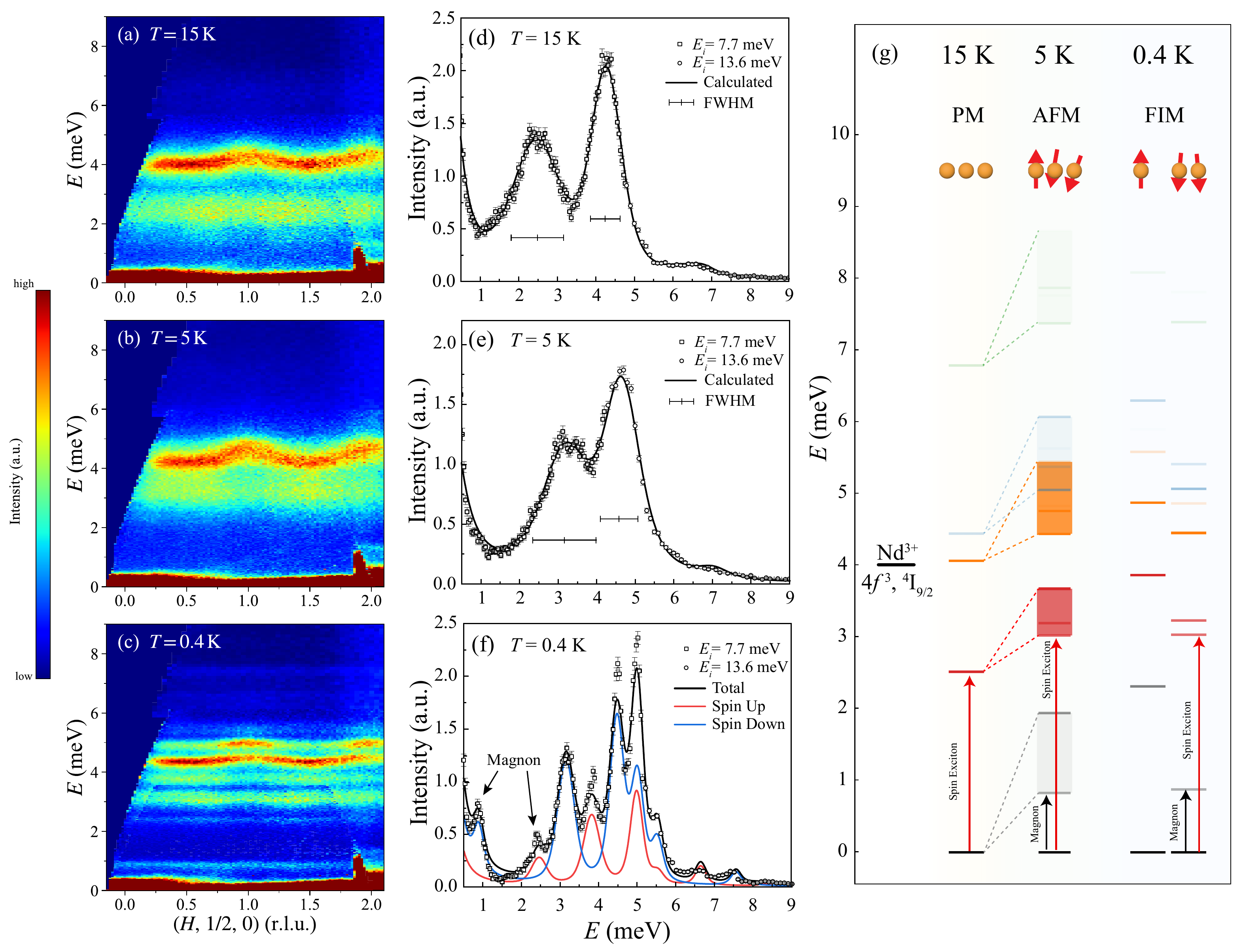}}
		\caption{\label{fig2} (a)--(c) INS spectra along $(H,\,1/2,\,0)$ at 15, 5, and 0.4~K, assembled from measurements with $E_{\rm i}=6.1$, 10.0, and 13.6~meV. Integration ranges are listed in Table~S1 of SM~\cite{SM}. (d)--(f) Energy cuts at $(1,\,1/2,\,0)$. Symbols are data and solid curves are calculated intensities. In (f), red and blue curves are the $\uparrow$ site and $\downarrow$ site contributions and the black curve is their sum. (g) Schematic evolution of the CEF levels and transitions inferred from experiment and calculation. The two groups of levels at 0.4~K correspond to the inequivalent $\uparrow$ and $\downarrow$ sites. Red and black arrows denote spin exciton transitions between different CEF manifolds and magnon transitions within the exchange-split Kramers ground doublet, respectively. For clarity, transitions are shown for only one representative set of levels at each temperature. Faint levels denote CEF states whose associated transitions are weak or unobservable in the measured neutron spectra, and the shaded ranges at 5~K represent the unresolved distribution associated with the incommensurate state.}
\end{figure*}

In this work, we use neutron scattering to track CEF excitations across the paramagnetic (PM), incommensurate AFM, and commensurate FIM phases of NdAlSi. In the PM phase, the CEF excitations are dispersive and thus are identified as spin excitons; they shift to higher energies and broaden in the incommensurate AFM phase, then split into resolved branches in the commensurate FIM phase. An effective CEF--exchange model accounts for this evolution through exchange-driven dispersion, itinerant-electron-induced renormalization of the local CEF environment, and molecular-field-induced splitting of the Kramers doublets. These results demonstrate that collective CEF excitations provide a sensitive probe of the coupling among localized $4f$ states, itinerant electrons, and magnetic order.

High-quality single crystals of NdAlSi were grown by the self-flux method~\cite{gaudet2021weyl,wang2022ndalsi}. The thermodynamic properties were characterized using a Physical Property Measurement System (PPMS), while inelastic neutron scattering (INS) measurements were performed on the thermal neutron time-of-flight spectrometer 4SEASONS at J-PARC~\cite{JPSJS.80SB.SB025,doi:10.1143/JPSJ.78.093002} to elucidate the CEF excitations in NdAlSi~\cite{10.1002/ejic.201801306}. Details of the sample preparation, characterization, and neutron experiments are provided in Note 1 of SM~\cite{SM}.

To interpret the observed excitations microscopically, we start from the electronic configuration of the Nd$^{3+}$ ion. It adopts a $4f^3$ configuration, $J=9/2$ ground multiplet that is split by the CEF into five Kramers doublets. The magnetic entropy approaches $R\ln10$, consistent with recovery of the full $J=9/2$ manifold [Fig.~\ref{fig1}(d)]. The broad Schottky anomaly near 18~K in the magnetic specific heat [Fig.~\ref{fig1}(c)] indicates a characteristic energy scale for the CEF excitations. Using the two-level Schottky expression $C_{\text{sch}} = \frac{R \Delta^2}{(k_{\rm B} T)^2} \frac{{\rm e}^{\Delta / k_{\rm B} T}}{\left(1 + {\rm e}^{\Delta / k_{\rm B} T}\right)^2}$, we estimate an excitation gap of $\varDelta \sim 4$~meV. The corresponding magnetic entropy, obtained by integrating $C_{\rm sch}/T$, also agrees well with the experimental result in the Schottky regime, as shown by the red curve in Fig.~\ref{fig1}(d).

\begin{figure}[t]
	\centerline{\includegraphics[width=0.5\textwidth]{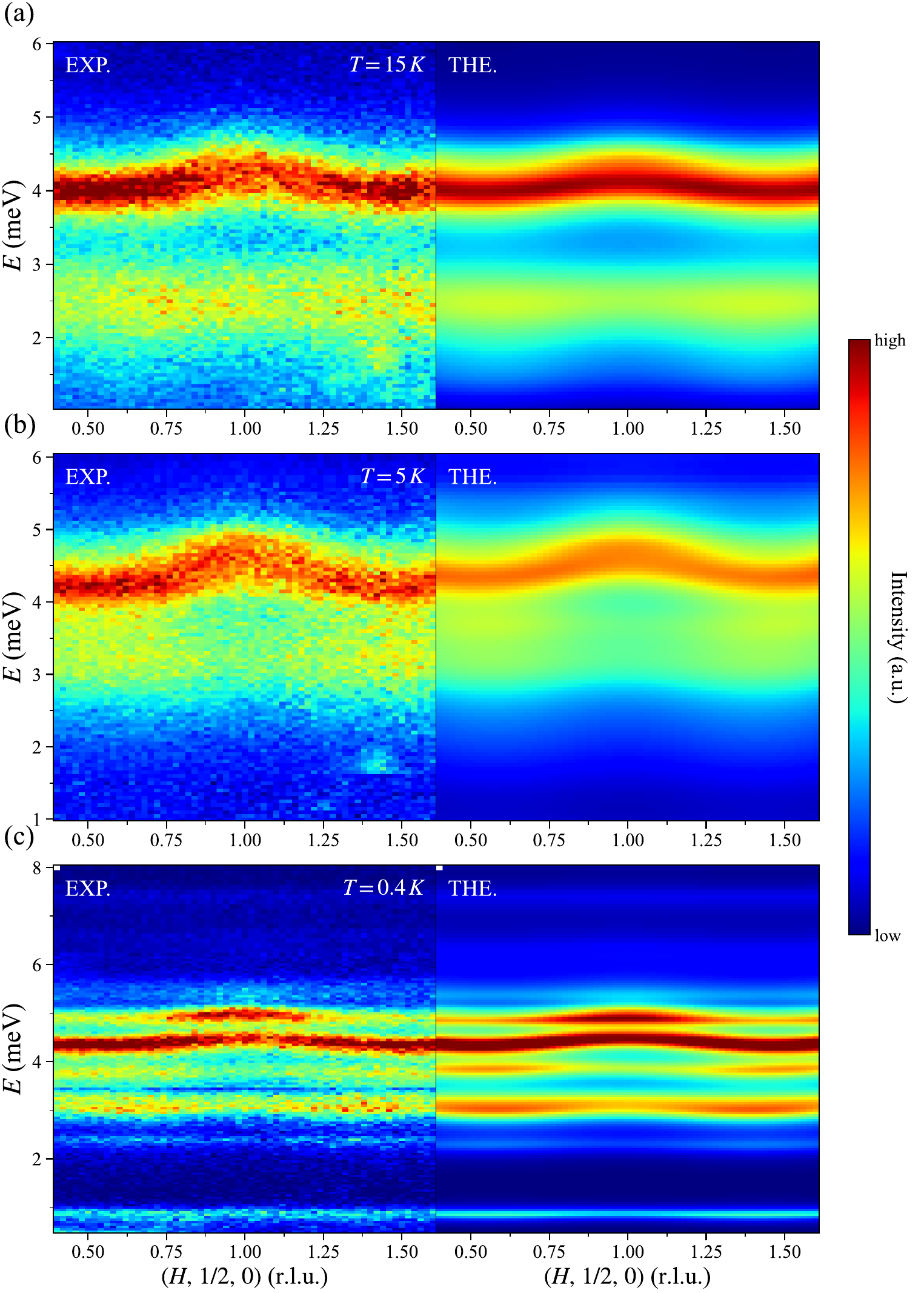}}
			\caption{\label{fig3} Experimental (left) and RPA-calculated (right) spectra along $(H,\,1/2,\,0)$ at (a) 15~K, (b) 5~K, and (c) 0.4~K. The experimental spectra were measured with $E_{\rm i}=10.0$~meV in (a) and (b), and assembled from measurements with $E_{\rm i}=6.1$ and 10.0~meV in (c).}
\end{figure}

The detailed CEF excitations of NdAlSi are further resolved by the INS spectra in Fig.~\ref{fig2}, which exhibit pronounced momentum and temperature dependence. At 15~K, in the PM phase, the spectra show several well-defined CEF-derived excitations below 10~meV, centered near 2.5, 4.2, and 6.3~meV. The dominant mode near 4.2~meV is clearly dispersive, propagating from about 3.8~meV at $X=(1/2,\,1/2,\,0)$ to about 4.4~meV at $N=(1,\,1/2,\,0)$ [Figs.~\ref{fig2}(a) and~\ref{fig2}(d)]. The presence of this dispersion above the magnetic ordering temperature $T_2$ rules out its assignment to a conventional magnon associated with static magnetic order and instead identifies it as a dispersive CEF excitation, namely a spin exciton. Upon cooling to 5~K, where NdAlSi enters the incommensurate AFM phase, the CEF-derived spectral features remain dispersive but shift to higher energies and become broader [Figs.~\ref{fig2}(b) and~\ref{fig2}(e)]. For example, at (1,\,1/2,\,0), the lower-energy mode shifts from approximately 2.5~meV at 15~K to 3.2~meV at 5~K, while its observed FWHM increases from $1.36(11)$ to $1.657(82)$~meV. It is worth noting that the hardening and broadening of these excitations are observed only in the incommensurate AFM phase. As reported in Ref.~\onlinecite{zxc4-6xvk}, the CEF excitations show only weak temperature dependence above $T_2$ but undergo abrupt changes in energy and linewidth upon crossing $T_2$, supporting the association of these anomalies with the magnetic transition rather than with a smooth thermal evolution. At 0.4~K, in the commensurate FIM phase, the spectra change qualitatively: the broadened features evolve into several resolved branches, and additional low-energy modes appear near 0.8 and 2.3~meV [Figs.~\ref{fig2}(c) and~\ref{fig2}(f)]. Additional INS results are presented in Note~2 and Fig.~S2 of SM~\cite{SM}.

To understand these observations, we model the excitations using an effective CEF--exchange Hamiltonian,
\begin{equation}\label{eq1}
H=\sum_i H_{\mathrm{CEF},i}+\sum_{\langle ij\rangle_\alpha}
\left[J_\alpha\,\mathbf{J}_i\!\cdot\!\mathbf{J}_j
+\mathbf{D}_{ij}\!\cdot\!(\mathbf{J}_i\!\times\!\mathbf{J}_j)\right],
\end{equation}
where the single-ion term $H_{\mathrm{CEF},i}$ contains all nine Stevens-operator terms allowed by the local $C_{2v}$ symmetry. To describe the shift of the CEF-derived modes across the magnetic transition, we use a minimal effective parametrization in which only the four leading anisotropy-related Stevens parameters, $B_2^0$, $B_2^2$, $B_4^0$, and $B_4^2$, are allowed to take different values in the PM and magnetically ordered phases (these values are kept the same in the incommensurate AFM and commensurate FIM phases). The physical origin of these parameter changes will be discussed later. The Dzyaloshinskii--Moriya interaction is included to account for the experimentally observed canted magnetic structure. We calculate the dynamical susceptibility within the random-phase approximation (RPA)~\cite{PhysRev.112.1900,10.1093/oso/9780198520276.001.0001}, so that the local CEF transitions are coupled by the momentum-dependent exchange kernel and acquire dispersion. Details of the RPA calculations are provided in Notes~3 and 4 of SM~\cite{SM}.

This effective model provides a unified interpretation of the temperature evolution. In the PM phase [Fig.~\ref{fig3}(a)], with time-reversal symmetry preserved, the CEF splits the $J=9/2$ multiplet of Nd$^{3+}$ into five Kramers doublets. The calculated CEF scheme contains four transitions from the ground doublet below 10~meV, two of which lie close to 4.2~meV and cannot be separately resolved within the experimental linewidth. The corresponding CEF eigenstates are listed in Table~S3 of the SM~\cite{SM}, and the calculated energy cut at $(1,\,1/2,\,0)$ closely reproduces the experimental spectrum [Fig.~\ref{fig2}(d)]. Intersite exchange couples these local CEF transitions between Nd sites, allowing them to propagate through the lattice as dispersive spin excitons.

In the incommensurate AFM phase at 5~K [Fig.~\ref{fig3}(b)], the excitations shift upward in energy. In the effective parametrization, this upward shift is captured by the increased magnitudes of the four leading CEF parameters, $B_2^0$, $B_2^2$, $B_4^0$, and $B_4^2$, whose fitted values are listed in Table~S2 of SM~\cite{SM}. The onset of magnetic order also generates molecular fields acting on the Nd moments. Because this phase is incommensurate, these molecular fields are spatially modulated and form a nearly continuous distribution of local environments. Consequently, the CEF levels undergo position-dependent shifts and splittings. The resulting transitions cannot be resolved individually within the finite instrumental energy resolution and instead appear as broadened spectral features, represented by the shaded ranges in Fig.~\ref{fig2}(g). As an example, a comparison between the calculated and experimental energy cuts at 5~K is shown in Fig.~\ref{fig2}(e), demonstrating good agreement. Similarly, the continuous distribution of ground-doublet splittings gives rise to a broadened magnon response near 1.8~meV; however, its calculated spectral weight is too weak to be resolved experimentally [Figs.~\ref{fig2}(g) and \ref{fig3}(b)].

In the commensurate FIM phase at 0.4~K [Fig.~\ref{fig3}(c)], the continuous distribution of molecular fields in the incommensurate phase is replaced by a discrete set of local magnetic environments. The $\uparrow\downarrow\downarrow$ magnetic structure contains one $\uparrow$ site and two $\downarrow$ sites per magnetic unit cell. The two $\downarrow$ sites experience the same out-of-plane molecular field. Although their in-plane molecular-field components are opposite because of the Dzyaloshinskii--Moriya interaction, their effects on the CEF scheme are equivalent. The relevant distinction is therefore between the $\uparrow$ and $\downarrow$ sites, which experience different out-of-plane molecular fields. These fields lift the Kramers degeneracy and produce two distinct sets of local CEF levels. The resulting level schemes are illustrated schematically in Fig.~\ref{fig2}(g), while the detailed results for the $\uparrow$ and $\downarrow$ sites are listed in Tables~S4 and S5 of the SM~\cite{SM}, respectively. Consequently, the CEF-derived spin excitons split into experimentally resolved branches. The molecular fields also split the ground-state doublet, giving rise to low-energy magnon modes near 0.8 and 2.3~meV. The site-resolved contributions are shown in Fig.~\ref{fig2}(f), where the calculated responses from the inequivalent $\uparrow$ and $\downarrow$ sites and their sum are compared directly with the experimental data at $\mathbf{Q}=(1,\,1/2,\,0)$. Owing to the neutron-scattering selection rules, only a subset of the allowed transitions carries appreciable spectral weight and is therefore visible experimentally.


The effective CEF--exchange model provides a consistent description of the excitation spectra at all measured temperatures, as shown in Fig.~\ref{fig3} and Fig.~S3 of SM~\cite{SM}. A key ingredient is the phase-dependent renormalization of selected CEF parameters (Note~4 of SM~\cite{SM}). This requirement is closely tied to the pronounced hardening of the CEF-derived modes across the magnetic transition, in contrast to their weak temperature dependence within the PM phase~\cite{zxc4-6xvk}. A fixed-CEF model based on the PM parameters cannot reproduce the overall hardening in the ordered phases, even when molecular-field-induced splitting and mixing of the Kramers doublets are included~\cite{10.1093/oso/9780198520276.001.0001}. These results indicate that the effective local CEF environment changes across the magnetic transition. The absence of a crystallographic transition makes a predominantly magnetoelastic origin unlikely~\cite{gaudet2021weyl}. We therefore regard the reconstruction of the itinerant electronic states as a likely microscopic origin of the effective CEF renormalization. In NdAlSi, the itinerant electronic states and magnetic order are closely intertwined~\cite{gaudet2021weyl,RN322,PhysRevX.14.021012}. The associated redistribution of itinerant electrons can modify the local screening environment of the Nd$^{3+}$ ions and thereby renormalize the effective CEF parameters.

We now turn to the evolution of the CEF parameters across the magnetic phase transition from the PM state to the incommensurate AFM phase. To account for the renormalization of both anisotropy components without overparameterizing the model, we find that allowing only $B_2^0$, $B_2^2$, $B_4^0$, and $B_4^2$ to vary provides the minimal necessary parametrization. Accordingly, these four parameters are varied between the PM and ordered phases, while the remaining five CEF parameters are kept fixed at their PM values (Table S2 of the SM~\cite{SM}). The parameters $B_2^0$ and $B_4^0$ describe the uniaxial CEF component along the $c$ axis, whereas $B_2^2$ and $B_4^2$ describe the in-plane twofold anisotropic component allowed by the local $C_{2v}$ symmetry. The magnitudes of all four parameters increase in the incommensurate AFM phase. Notably, the enhancement of $B_2^2$ and $B_4^2$ may reflect a stripe-like reconstruction of the itinerant states associated with the nesting vector near $(2/3,\,2/3,\,0)$~\cite{gaudet2021weyl}. Given that the most significant reconstruction occurs at the PM-to-AFM transition, we keep these parameters unchanged when the system further orders into the commensurate FIM phase. The involvement of itinerant electrons is further supported by the close correspondence between the magnetic ordering and Fermi-surface nesting vectors~\cite{gaudet2021weyl,wang2022ndalsi,PhysRevB.109.L201108,PhysRevX.14.021012}, as well as the extended-range, sign-changing exchange interactions characteristic of itinerant-electron-mediated RKKY coupling~\cite{lygouras2024magneticexcitationsinteractionsweyl}. Itinerant electrons therefore play a dual role: they help mediate the intersite exchange that transforms local CEF excitations into dispersive spin excitons, while their reconstruction across the magnetic phases modifies the local CEF environment. Spin excitons thus provide a direct spectroscopic link among itinerant electrons, magnetic order, and CEF physics in rare-earth systems.
	

In summary, comprehensive thermodynamic and INS measurements on high-quality NdAlSi single crystals reveal dispersive spin excitons that are highly sensitive to the underlying magnetic order. These excitons exhibit three experimentally distinct regimes of evolution: in the PM phase, they become dispersive through intersite exchange; in the incommensurate AFM phase, they harden and broaden; and in the commensurate FIM phase, they split into resolved branches under internal fields. These findings establish NdAlSi as a promising platform for exploring spin excitons that carry signatures of both localized $4f$ physics and itinerant-electron-mediated magnetism in rare-earth intermetallics.

\bigskip

$Acknowledgments$---The work was supported by the National Natural Science Foundation of China with Grant No.~12225407, the National Key Projects for Research and Development of China with Grants No.~2024YFA1409200 and No.~2021YFA1400400, the National Natural Science Foundation of China with Grants No.~12434005, No.~12622409, No.~12374137, No.~12550405, and No.~12404173, the Natural Science Foundation of Jiangsu Province with Grants No.~BK20233001, No.~BK20241250, and No.~BK20241251, the Xiaomi Young Scholars -- Technology Innovation Award, and the Fundamental Research Funds for the Central Universities with Grants No.~KG202501 and No.~14380262. The neutron experiment at the Materials and Life Science Experimental Facility of the J-PARC was performed under a user program (Proposal No.~2022B0166).


%

\end{document}